\documentclass[aps,prb,reprint,superscriptaddress,amsmath,amssymb,
  nobibnotes,nofootinbib,longbibliography,floatfix]{revtex4-2}
\usepackage[T1]{fontenc}
\usepackage{lmodern}
\usepackage{microtype}
\usepackage{graphicx}
\usepackage{xcolor}
\definecolor{linkblue}{RGB}{19,67,106}
\usepackage[colorlinks=true,allcolors=linkblue,bookmarksnumbered=true]{hyperref}
\hypersetup{
  pdftitle={Layer-dependent electron-phonon coupling and superconductivity in MgB2-type ternary borides},
  pdfauthor={Feng Zheng, Shiya Chen, Tianqi Wan, Zhen Zhang, Vladimir Antropov, Kai-Ming Ho, Yang Sun}
}

\newcommand{\PaperTitle}{Layer-dependent electron--phonon coupling and superconductivity in%
  \texorpdfstring{\\MgB$_{2}$}{ MgB2}-type ternary borides}
\newcommand{\Jimei}{School of Science, Jimei University, Xiamen 361021, China}
\newcommand{\Xiamen}{Department of Physics, Xiamen University, Xiamen 361005, China}
\newcommand{\IowaState}{Department of Physics and Astronomy, Iowa State University, Ames, Iowa 50011, USA}
\newcommand{\AmesLab}{Ames National Laboratory, U.S. Department of Energy, Ames, Iowa 50011, USA}
\newcommand{\EqualCredit}{F.~Z. and S.~C. contributed equally.}

\begin{document}

\title{\PaperTitle}

\author{Feng Zheng}
\thanks{\EqualCredit}
\affiliation{\Jimei}

\author{Shiya Chen}
\thanks{\EqualCredit}
\affiliation{\Xiamen}

\author{Tianqi Wan}
\affiliation{\Xiamen}

\author{Zhen Zhang}
\affiliation{\Xiamen}

\author{\texorpdfstring{\\}{}Vladimir Antropov}
\affiliation{\IowaState}
\affiliation{\AmesLab}

\author{Kai-Ming Ho}
\affiliation{\IowaState}

\author{Yang Sun}
\email{yangsun@xmu.edu.cn}
\affiliation{\Xiamen}

\date{December 30, 2026}

\begin{abstract}
We combine MatterSim-based convex-hull prescreening with a zone-center electron--phonon
coupling (EPC) descriptor, $\lambda_{\Gamma}$, to screen MgB$_{2}$-type ternary borides for
superconductivity at ambient pressure. Of the 5,928 structures screened, 25 meet the
screening criteria and are dynamically stable. MatterSim captures the overall trend in
thermodynamic stability, while density-functional theory refines the stability ranking. Full
Brillouin-zone EPC calculations predict that ten compounds, including nine X$_{2}$YB$_{6}$
borides and KAlB$_{4}$, have Allen--Dynes superconducting transition temperatures
($T_{\mathrm{c}}$) above the value of 22.3~K calculated for MgB$_{2}$ using the same
protocol. In the nine X$_{2}$YB$_{6}$ compounds, the neighboring metal layers affect the
distribution of B $\sigma$ states at the Fermi level. In each compound, in-plane vibrations
of the B layer with the higher $\sigma$ density of states contribute more to the EPC. In
Ni$_{2}$TiB$_{6}$, strong coupling to both in-plane B vibrations and Ni modes yields the
highest predicted $T_{\mathrm{c}}$ among the candidates (43.8~K). These results highlight
the interplay between layer-dependent electronic structure and metal vibrations in enhancing
superconductivity and provide an efficient framework for exploring MgB$_{2}$-type
superconductors and related materials.
\end{abstract}

\maketitle

\section{Introduction}
\label{sec:intro}

Raising the transition temperature ($T_{\mathrm{c}}$) of superconductors at ambient pressure
remains a central goal in condensed-matter physics. Light elements support high-frequency
lattice vibrations, and strong covalent bonds can give rise to strong electron--phonon
coupling (EPC). These properties have motivated searches for superconductors in doped
hydrides, borides, and carbides~\cite{ref1,ref2,ref3,ref4,ref5,ref6,ref7}. Recent
developments of computational search of superconducting materials have achieved great
success~\cite{ref8,ref9,ref10,ref11,ref12}. Several superconductors were first predicted and
later synthesized, including H$_{3}$S~\cite{ref13,ref14}, CaH$_{6}$~\cite{ref15,ref16},
LaH$_{10}$~\cite{ref17,ref18}, LaBeH$_{8}$~\cite{ref5,ref19},
Mg$_{2}$RhH$_{6}$~\cite{ref20,ref21,ref22}, and the boron-carbon clathrate
SrB$_{3}$C$_{3}$~\cite{ref23}. Now, extending the same route across a wide chemical space
remains computationally cost, which are largely limited by two sets of simulations. The
first is the density-functional evaluation of structural stability. A structure search, or a
systematic substitution over many elements and structural motifs, requires a large number of
relaxations before a convex hull can be drawn and the low-energy candidates kept. The second
is the $T_{\mathrm{c}}$ calculation, which is extremely expensive if one performs
electron--phonon calculations for each low-energy stable candidate. Reducing either cost
would allow many more compositions and structures to be explored. For this purpose, several
efficient descriptors have been developed to estimate the superconducting properties of
candidate materials~\cite{ref24,ref25,ref26,ref27,ref28}. For instance, a fast-screening
method based on the zone-center electron--phonon coupling $\lambda_{\Gamma}$~\cite{ref24}
was found to be approximately 20 times faster than a full electron--phonon calculation, thus
opening the door to discovering many superconducting compounds in recent years, such as
borides~\cite{ref7,ref29}, boron-carbon compounds~\cite{ref30,ref31,ref32}, X$_{2}$MH$_{6}$
system~\cite{ref21,ref33}.

Although the cost of evaluating superconducting behavior has been reduced, identifying
low-energy candidates by direct DFT in the large pools generated by crystal-structure
prediction or elemental substitution remains computationally demanding. Recently,
foundational atomistic models (FAMs) or universal force fields have been developed to
provide near-\emph{ab initio} accuracy with a speedup of at least three orders of magnitude
compared to DFT calculation. These FAMs, such as MatterSim~\cite{ref34}, MACE~\cite{ref35},
M3GNet~\cite{ref36} and CHGNet~\cite{ref37}, are trained on large libraries of
density-functional relaxation compounds covering most elements on the periodic table. These
potentials can therefore relax the cell and the internal coordinates of a substituted
structure together, and rank its energy above the convex hull, without a system-specific
refit and at a cost far below a density-functional relaxation of every candidate. This
development, combined with the fast evaluation of the superconducting behavior, should
provide much faster exploration of superconducting candidates.

In this work, we employ one of the FAMs, MatterSim model~\cite{ref34}, for structural
relaxation and convex-hull construction and the zone-center EPC descriptor
$\lambda_{\Gamma}$~\cite{ref24} to rank candidates by their EPC strength. As a first
application, we explore superconductivity in ternary metal borides derived from the
well-known MgB$_{2}$ prototype~\cite{ref38}, which exhibits a remarkably high experimental
$T_{\mathrm{c}}$ of 39~K at ambient pressure for a conventional phonon-mediated
superconductor. The layered ternary metal borides are generated by substituting metallic
elements in MgB$_{2}$-type supercells with 39 elements. Starting from 5,928 structures, the
workflow identified 25 dynamically stable candidates, among which 10 have $T_{\mathrm{c}}$
above that of the calculated MgB$_{2}$ reference. The mechanisms underlying the enhancement
of $T_{\mathrm{c}}$ among these compounds are analyzed.

\section{Computational methods}
\label{sec:methods}

\subsection{MatterSim relaxation and convex-hull screening}
\label{sec:mattersim}

MatterSim calculations were performed using the pretrained MatterSim-v1.0.0-5M
model~\cite{ref34} through the Atomic Simulation Environment (ASE) interface~\cite{ref39}.
Structural relaxations employed the FIRE optimizer~\cite{ref40}. Structural relaxation was
terminated when the maximum force was below 0.05~eV/\AA{}. MatterSim predicts the total
energy, atomic forces, and stress tensor. For each candidate system, the relaxed structure
was combined with the relevant competing reference phases obtained from the Materials
Project~\cite{ref41}. The energy of these phases was recalculated with the MatterSim model,
which were used to construct the corresponding ternary convex hull. The energy above the
convex hull, $E_{\mathrm{d}}^{\mathrm{MS}}$, was defined as the difference between the
MatterSim formation energy per atom of a candidate and the minimum formation energy
attainable at the same composition through linear combinations of competing phases.

\subsection{DFT calculation}
\label{sec:dft}

DFT calculations were performed using the VASP code~\cite{ref42,ref43}, which employs the
projector augmented wave (PAW) method~\cite{ref44}. The exchange and correlation energy is
treated with the spin-polarized generalized gradient approximation (GGA) and parameterized
by the Perdew--Burke--Ernzerhof formula (PBE)~\cite{ref45}. A plane-wave basis was used with
a kinetic energy cutoff of 520~eV, and the convergence criterion for the total energy was
set to $10^{-5}$~eV. Monkhorst--Pack's sampling scheme~\cite{ref46} was adopted for
Brillouin-zone sampling with a $\mathbf{k}$-point spacing of $2\pi\times 0.033$~\AA$^{-1}$.
The lattice and atomic coordinates are fully relaxed until the force on each atom is less
than 0.01~eV/\AA{}. All spin-polarized structural optimizations were initialized in a
ferromagnetic configuration.

\subsection{Electron--phonon coupling calculation}
\label{sec:epc}

The high-throughput screening of strong electron--phonon coupling (EPC) in these metal
borides is based on the fast frozen-phonon calculation of the zone-center EPC
strength~\cite{ref24} defined by
\begin{equation}
  \lambda_{\Gamma} = \sum_v \lambda_{\Gamma v},
  \label{eq:lambda-gamma}
\end{equation}
where $\sum_v$ indicates the summation of all modes at zone-center $\Gamma$.
$\lambda_{\Gamma v}$ is defined by
\begin{equation}
  \lambda_{\Gamma v} =
  \frac{\widetilde{\omega}_{\Gamma v}^{2}-\omega_{\Gamma v}^{2}}
       {4\omega_{\Gamma v}^{2}},
  \label{eq:lambda-mode}
\end{equation}
where $\widetilde{\omega}_{\Gamma v}$ and $\omega_{\Gamma v}$ are unscreened and screened
phonon frequencies of mode $v$ at the zone-center, respectively. The screened phonon
frequencies were calculated using the primitive cell and the finite-displacement method
implemented in Phonopy~\cite{ref47}. The displacement amplitude in the frozen-phonon
calculations was 0.03~\AA{}. The total-energy convergence criterion was $10^{-8}$~eV.

Full Brillouin-zone EPC constants and the superconducting transition temperature
$T_{\mathrm{c}}$ were calculated using density-functional perturbation theory
(DFPT)~\cite{ref48} as implemented in Quantum ESPRESSO~\cite{ref49,ref50}. Norm-conserving
pseudopotentials~\cite{ref51} with the PBE functional were used. After convergence testing,
the plane-wave and charge-density cutoffs were set to 80 and 520~Ry, respectively.
Monkhorst--Pack's sampling scheme~\cite{ref46} was adopted for Brillouin-zone sampling with
a $\mathbf{k}$-point grid of $2\pi\times 0.02$~\AA$^{-1}$. Self-consistent field (SCF)
calculations were performed with a $\mathbf{k}$ mesh twice as dense as the sampling mesh,
followed by DFPT calculations using the same $\mathbf{k}$ mesh; the $\mathbf{q}$ mesh was
one quarter as dense as the $\mathbf{k}$ mesh. The superconducting $T_{\mathrm{c}}$ is
estimated from the Allen--Dynes modified McMillan equation~\cite{ref52,ref53}, which
includes the strong-coupling and shape-correction factors $f_1$ and $f_2$. The Coulomb
repulsion constant is taken as $\mu^* = 0.1$, corresponding to the optimistic limit commonly
used for such estimates.

\section{Results}
\label{sec:results}

\subsection{High-throughput screening}
\label{sec:workflow}

\begin{figure*}[!tp]
  \centering
  \includegraphics[trim=0 105bp 0 45bp,clip,width=0.92\textwidth]{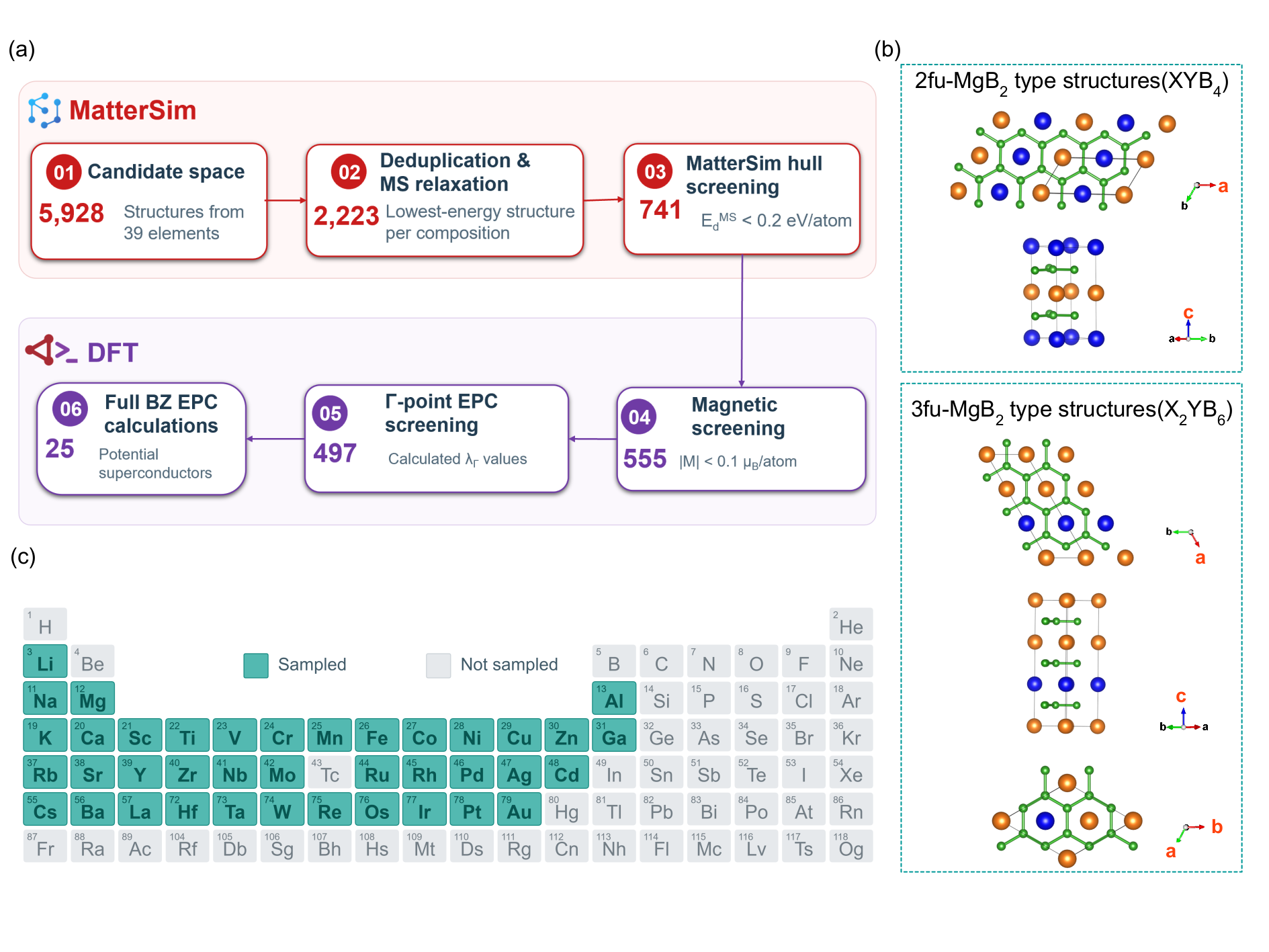}
  \caption{%
    High-throughput screening workflow and search space for MgB$_{2}$-type ternary borides.
    (a) Structural enumeration, deduplication, and MatterSim relaxation followed by
    MatterSim convex-hull screening, magnetic filtering, and $\Gamma$-point EPC screening
    and full Brillouin-zone EPC calculations. (b) Representative 2fu XYB$_{4}$ and 3fu
    X$_{2}$YB$_{6}$/XY$_{2}$B$_{6}$ models generated by supercell expansion and metal
    substitution. Orange and blue spheres denote the two metal species, and green spheres
    denote B. Bold red axes indicate expansion directions. (c) Metallic elements sampled on
    the Mg sublattice appear in teal and unsampled elements in gray.}
  \label{fig:workflow}
\end{figure*}

Figure~\ref{fig:workflow}(a) summarizes the construction and hierarchical screening of the
MgB$_{2}$-type chemical space. The first step was to define the candidate space by
constructing 2fu and 3fu structural models with systematic elemental substitutions. As
illustrated in Fig.~\ref{fig:workflow}(b), in each model, the bold red crystallographic axis
denotes the expansion direction. The two 2fu XYB$_{4}$ models were obtained by doubling the
primitive MgB$_{2}$ cell along the $a$ and $c$ directions, respectively. The three 3fu
models were generated by tripling the primitive cell along $a$, tripling it along $c$, and
constructing an in-plane $\sqrt{3}\times\sqrt{3}$ supercell in the $ab$ plane, respectively.
For each pair of metal elements X and Y, both site assignments were considered, yielding
X$_{2}$YB$_{6}$ and XY$_{2}$B$_{6}$. The elemental search space is shown in
Fig.~\ref{fig:workflow}(c). The search space comprises 39 metallic elements for substitution
on the Mg sublattice.

Combining these elemental substitutions with the structural variants generated 5,928 initial
candidates. MatterSim relaxation, retaining only the lowest-energy configuration at each
composition, reduced the set to 2,223 distinct ternary compositions. Convex-hull screening
with MatterSim then kept 741 candidates with $E_{\mathrm{d}}^{\mathrm{MS}} < 0.20$~eV/atom.
These structures were subsequently reoptimized within spin-polarized density-functional
theory using the PBE exchange-correlation functional. The corresponding competing phases
were recalculated with the same settings, and each binary or ternary phase diagram was
rebuilt to obtain the DFT energy above the hull, $E_{\mathrm{d}}^{\mathrm{DFT}}$. This
second hull construction validates the reliability of the MatterSim-calculated
$E_{\mathrm{d}}^{\mathrm{MS}}$. Among the structures for DFT calculations, 574 have
$E_{\mathrm{d}}^{\mathrm{DFT}} < 0.20$~eV/atom. We used the DFT hull distance to assess
stability without imposing a strict cutoff for EPC screening. Magnetic screening identified
555 candidates with an absolute magnetic moment below 0.1~$\mu_{\mathrm{B}}$/atom. We
obtained results for 497 of these candidates from $\Gamma$-point EPC screening. Based on the
resulting $\lambda_{\Gamma}$ ranking and phonon calculations, 25 dynamically stable
candidates with $\lambda_{\Gamma} > 0.3$ were selected for full Brillouin-zone EPC
calculations. Overall, starting from 5,928 structures, the hierarchical workflow efficiently
narrowed the candidate pool to 25 potential superconductors.

\subsection{MatterSim stability landscape and DFT validation}
\label{sec:stability}

\begin{figure*}[!tp]
  \centering
  \includegraphics[width=0.97\textwidth]{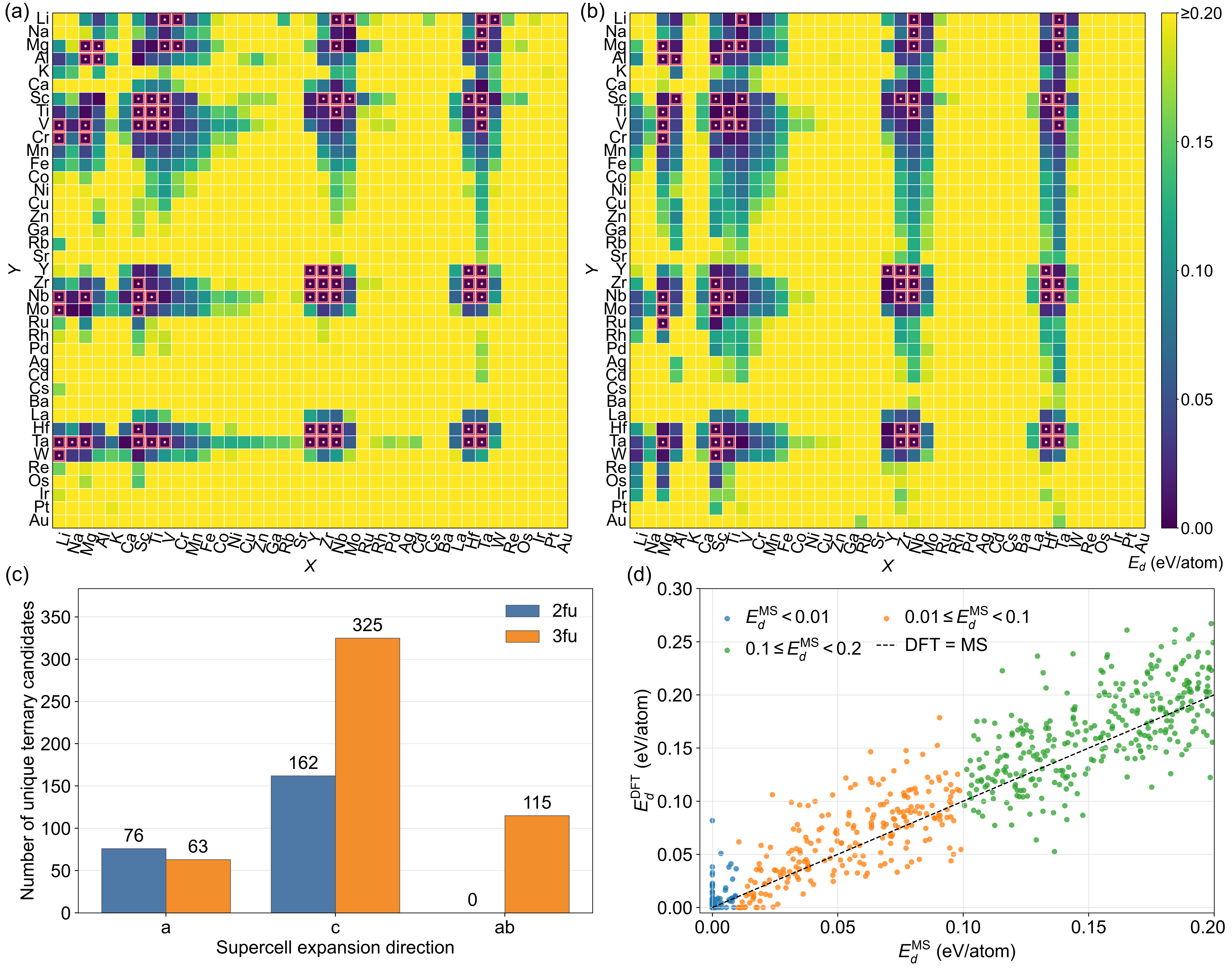}
  \caption{%
    MatterSim stability landscape and comparison with density-functional theory. MatterSim
    energies above the convex hull, $E_{\mathrm{d}}^{\mathrm{MS}}$, for the lowest-energy
    configurations of each composition in the (a) 2fu and (b) 3fu families. The axes give
    the two metal species, corresponding to XYB$_{4}$ in (a) and X$_{2}$YB$_{6}$ in (b);
    diagonal cells show binary XB$_{2}$ compositions. The color scale runs from 0 to
    0.20~eV/atom and saturates at the upper end. Cells with $E_{\mathrm{d}}^{\mathrm{MS}} <
    0.001$~eV/atom are outlined in frames with white centers. (c) Number of unique ternary
    candidates ($E_{\mathrm{d}}^{\mathrm{MS}} < 0.20$~eV/atom) retained by the MatterSim
    screen, sorted by supercell expansion direction ($a$, $c$, and $ab$) and by the 2fu and
    3fu family. (d) Comparison of $E_{\mathrm{d}}^{\mathrm{MS}}$ and
    $E_{\mathrm{d}}^{\mathrm{DFT}}$. Colors denote the MatterSim screening windows shown in
    the legend, and the dashed line indicates $E_{\mathrm{d}}^{\mathrm{DFT}} =
    E_{\mathrm{d}}^{\mathrm{MS}}$.}
  \label{fig:stability}
\end{figure*}

The MatterSim convex-hull maps in Figs.~\ref{fig:stability}(a) and \ref{fig:stability}(b)
reveal chemically structured low-energy regions rather than a random distribution. Using an
on-hull tolerance of $E_{\mathrm{d}}^{\mathrm{MS}} < 0.001$~eV/atom, we identified 33 2fu
and 52 3fu structures as the ground states, marked by red frames with white centers in
Figs.~\ref{fig:stability}(a) and \ref{fig:stability}(b). In both maps, the most prominent
low-$E_{\mathrm{d}}^{\mathrm{MS}}$ basins are concentrated among Mg, Al, and early
transition metals of groups 3--5 (Sc, Y, Ti, Zr, Hf, V, Nb, and Ta). Additional low-energy
regions are also observed for the group-6 refractory metals Mo and W. By contrast,
combinations dominated by late transition metals generally exhibit larger
$E_{\mathrm{d}}^{\mathrm{MS}}$ values, although several exceptions remain. The same
composition-dependent low-energy basins appear in both 2fu and 3fu maps, indicating that
elemental chemistry primarily governs the overall stability landscape. Within those basins,
different expansion directions and cation orderings compete, and expansion along the $c$
axis is the one most often retained as the lowest-energy configuration shown in
Fig.~\ref{fig:stability}(c).

Figure~\ref{fig:stability}(d) shows a positive correlation between
$E_{\mathrm{d}}^{\mathrm{MS}}$ and $E_{\mathrm{d}}^{\mathrm{DFT}}$ for structures evaluated
using both methods, so MatterSim captures the overall stability trend. The points lie on
both sides of the line $E_{\mathrm{d}}^{\mathrm{DFT}} = E_{\mathrm{d}}^{\mathrm{MS}}$, but
$E_{\mathrm{d}}^{\mathrm{DFT}}$ is larger for many candidates, particularly those with
$E_{\mathrm{d}}^{\mathrm{MS}} < 0.1$~eV/atom. For most structures the difference remains
within about 0.1~eV/atom, and the separation among the three MatterSim windows is preserved.
Structures placed on or near the hull by MatterSim remain at low
$E_{\mathrm{d}}^{\mathrm{DFT}}$. The root-mean-square errors (RMSEs) of the MatterSim
predictions relative to DFT are 37.6~meV/atom for the total energy per atom and
28.9~meV/atom for the energy above the convex hull. The latter is substantially smaller than
the screening threshold of 200~meV/atom. These results support the use of MatterSim for
large-scale stability prescreening, followed by DFT calculations for quantitative stability
assessment and final ranking.

\subsection{EPC landscape and high-\texorpdfstring{$T_{\mathrm{c}}$}{Tc} candidates}
\label{sec:candidates}

\begin{figure*}[!tp]
  \centering
  \includegraphics[width=0.97\textwidth]{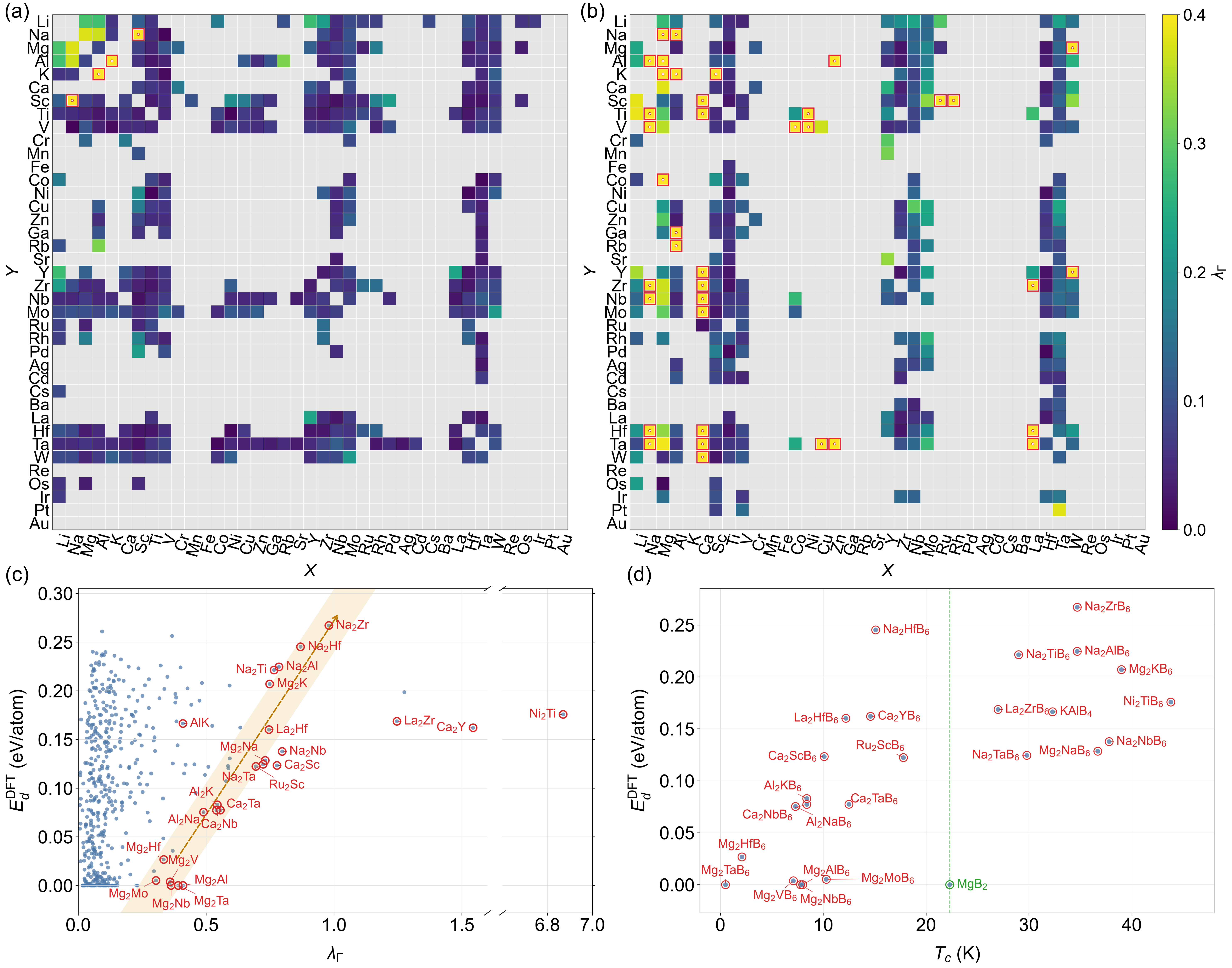}
  \caption{%
    Zone-center EPC descriptor and superconducting properties of MgB$_{2}$-type ternary
    borides. (a,b) Maps of $\lambda_{\Gamma}$ for the 2fu XYB$_{4}$ and 3fu X$_{2}$YB$_{6}$
    families, respectively, using the same metal-axis convention as
    Fig.~\ref{fig:stability}. Red frames identify $\lambda_{\Gamma} > 0.4$, and gray cells
    indicate unavailable values. (c) $E_{\mathrm{d}}^{\mathrm{DFT}}$ versus
    $\lambda_{\Gamma}$. Red open circles identify the 25 compounds listed in
    Table~\ref{tab:candidates}. Labels omit B. The orange arrow and shaded band are
    qualitative trend guides. The broken axis displays the Ni$_{2}$TiB$_{6}$ outlier. (d)
    $E_{\mathrm{d}}^{\mathrm{DFT}}$ versus $T_{\mathrm{c}}$ from full Brillouin-zone EPC
    calculations. The green symbol and vertical dashed line indicate the MgB$_{2}$ reference
    calculated using the same protocol.}
  \label{fig:screening}
\end{figure*}

Figures~\ref{fig:screening}(a) and \ref{fig:screening}(b) map $\lambda_{\Gamma}$ across the
MatterSim-prescreened 2fu and 3fu chemical spaces. The distributions of enhanced
$\lambda_{\Gamma}$ values differ noticeably between the two model families. In the 2fu
space, high-$\lambda_{\Gamma}$ values are rare and appear only as a few isolated
compositions. In contrast, the 3fu map contains a much larger number of
enhanced-$\lambda_{\Gamma}$ candidates, with several localized high-coupling regions
recurring in specific composition families, particularly among Na-, Mg-, Al-, Ca-, and
La-containing systems. Consequently, the retained high-priority superconducting candidates
are dominated by 3fu structures.

\begin{table*}[!tp]
  \caption{%
    Zone-center descriptor $\lambda_{\Gamma}$, full Brillouin-zone EPC constant $\lambda$,
    logarithmic phonon frequency $\omega_{\log}$, calculated $T_{\mathrm{c}}$, MatterSim
    energy above the hull $E_{\mathrm{d}}^{\mathrm{MS}}$, and structural motif for the 25
    candidates, ordered by decreasing $T_{\mathrm{c}}$.}
  \label{tab:candidates}
  \centering
  \renewcommand{\arraystretch}{1.0}
  \begin{ruledtabular}
    \begin{tabular}{lcccccc}
      Compound & $\lambda_{\Gamma}$ & $\lambda$ & $\omega_{\log}$ (K) &
      $T_{\mathrm{c}}$ (K) & $E_{\mathrm{d}}^{\mathrm{MS}}$ (meV/atom) & Motif \\
      \hline
      Ni$_{2}$TiB$_{6}$   & 6.87 & 1.51 & 331 & 43.8 & 181 & 3fu-c \\
      Mg$_{2}$KB$_{6}$    & 0.75 & 0.89 & 640 & 39.0 & 193 & 3fu-c \\
      Na$_{2}$NbB$_{6}$   & 0.80 & 1.01 & 500 & 37.8 & 114 & 3fu-c \\
      Mg$_{2}$NaB$_{6}$   & 0.73 & 0.86 & 654 & 36.7 & 124 & 3fu-c \\
      Na$_{2}$ZrB$_{6}$   & 0.98 & 0.97 & 494 & 34.7 & 199 & 3fu-c \\
      Na$_{2}$AlB$_{6}$   & 0.79 & 0.88 & 587 & 34.7 & 198 & 3fu-c \\
      KAlB$_{4}$          & 0.41 & 0.78 & 695 & 32.3 & 124 & 2fu-c \\
      Na$_{2}$TaB$_{6}$   & 0.72 & 0.88 & 493 & 29.8 & 103 & 3fu-c \\
      Na$_{2}$TiB$_{6}$   & 0.77 & 0.86 & 514 & 29.0 & 156 & 3fu-c \\
      La$_{2}$ZrB$_{6}$   & 1.25 & 1.56 & 197 & 27.0 & 134 & 3fu-c \\
      Ru$_{2}$ScB$_{6}$   & 0.69 & 0.93 & 270 & 17.8 & 153 & 3fu-ab \\
      Na$_{2}$HfB$_{6}$   & 0.87 & 0.62 & 580 & 15.1 & 179 & 3fu-c \\
      Ca$_{2}$YB$_{6}$    & 1.54 & 0.69 & 420 & 14.6 & 158 & 3fu-c \\
      Ca$_{2}$TaB$_{6}$   & 0.56 & 0.63 & 466 & 12.5 &  73 & 3fu-c \\
      La$_{2}$HfB$_{6}$   & 0.75 & 0.72 & 319 & 12.2 & 127 & 3fu-c \\
      Mg$_{2}$MoB$_{6}$   & 0.30 & 0.58 & 490 & 10.3 &   0 & 3fu-c \\
      Ca$_{2}$ScB$_{6}$   & 0.78 & 0.57 & 509 & 10.1 & 142 & 3fu-c \\
      Al$_{2}$KB$_{6}$    & 0.54 & 0.51 & 608 &  8.4 &  73 & 3fu-c \\
      Ca$_{2}$NbB$_{6}$   & 0.54 & 0.54 & 511 &  8.4 &  79 & 3fu-c \\
      Mg$_{2}$AlB$_{6}$   & 0.41 & 0.48 & 741 &  8.0 &   0 & 3fu-c \\
      Mg$_{2}$NbB$_{6}$   & 0.36 & 0.51 & 577 &  7.8 &   0 & 3fu-c \\
      Al$_{2}$NaB$_{6}$   & 0.49 & 0.48 & 708 &  7.3 &  74 & 3fu-c \\
      Mg$_{2}$VB$_{6}$    & 0.36 & 0.51 & 541 &  7.1 &   0 & 3fu-c \\
      Mg$_{2}$HfB$_{6}$   & 0.33 & 0.37 & 817 &  2.1 &   8 & 3fu-c \\
      Mg$_{2}$TaB$_{6}$   & 0.39 & 0.31 & 821 &  0.5 &   0 & 3fu-c \\
    \end{tabular}
  \end{ruledtabular}
\end{table*}

Figure~\ref{fig:screening}(c) plots $E_{\mathrm{d}}^{\mathrm{DFT}}$ against
$\lambda_{\Gamma}$ for 480 candidates for which both quantities were calculated. Red circles
identify the 25 compounds listed in Table~\ref{tab:candidates}. Overall,
$E_{\mathrm{d}}^{\mathrm{DFT}}$ increases with $\lambda_{\Gamma}$, as shown by the orange
band. Compounds with high $\lambda_{\Gamma}$ are the more likely to exhibit strong EPC, but
they tend to have a larger $E_{\mathrm{d}}^{\mathrm{DFT}}$ and are therefore less stable.
This trend agrees with the competition between EPC and structural stability reported in our
previous work~\cite{ref7}. Four compounds lie to the right of the band: they combine a high
$\lambda_{\Gamma}$ with $E_{\mathrm{d}}^{\mathrm{DFT}} < 0.2$~eV/atom, namely
La$_{2}$ZrB$_{6}$, Ca$_{2}$YB$_{6}$, Ni$_{2}$VB$_{6}$, and Ni$_{2}$TiB$_{6}$.
Ni$_{2}$TiB$_{6}$ stands out as a pronounced high-$\lambda_{\Gamma}$ outlier.

Full Brillouin-zone DFPT calculations were then carried out for the candidates marked in
Fig.~\ref{fig:screening}(c). Of these, 25 are dynamically stable, and ten have
$T_{\mathrm{c}}$ values higher than that of MgB$_{2}$ treated with the same protocol. These
include nine X$_{2}$YB$_{6}$ borides and one XYB$_{4}$ compound (KAlB$_{4}$). For
comparison, applying the same computational protocol and the same $\mathbf{k}$- and
$\mathbf{q}$-mesh densities to MgB$_{2}$ yields an Allen--Dynes $T_{\mathrm{c}}$ of 22.3~K.
This matches earlier calculations~\cite{ref54} but falls well below the experimental value
of 39~K~\cite{ref38}, mainly because the isotropic McMillan--Allen--Dynes estimate is used.
Ni$_{2}$TiB$_{6}$, which has the largest $\lambda_{\Gamma}$, also has the highest
$T_{\mathrm{c}}$ of 43.8~K. The other nine, listed in order of decreasing $T_{\mathrm{c}}$,
are Mg$_{2}$KB$_{6}$, Na$_{2}$NbB$_{6}$, Mg$_{2}$NaB$_{6}$, Na$_{2}$ZrB$_{6}$,
Na$_{2}$AlB$_{6}$, KAlB$_{4}$, Na$_{2}$TaB$_{6}$, Na$_{2}$TiB$_{6}$, and La$_{2}$ZrB$_{6}$,
from 39.0~K down to 27.0~K. Table~\ref{tab:candidates} lists $\lambda_{\Gamma}$, the
superconducting parameters, $E_{\mathrm{d}}^{\mathrm{MS}}$ and structural motif of all 25
predicted compounds. Nearly all of the 25 compounds, including all ten with $T_{\mathrm{c}}$
above the MgB$_{2}$ reference, come from cells expanded along the $c$ axis.
Fig.~\ref{fig:stability}(c) shows that this expansion more often gives the lower-energy
structure and is therefore more likely to pass the stability screen. It does not mean that
the EPC is stronger for a $c$-axis expansion than for an expansion along the other
directions of the MgB$_{2}$ prototype.

\subsection{Microscopic origin of enhanced superconductivity in \texorpdfstring{X$_{2}$YB$_{6}$}{X2YB6}}
\label{sec:microscopic}

\begin{figure*}[!tp]
  \centering
  \includegraphics[width=0.93\textwidth]{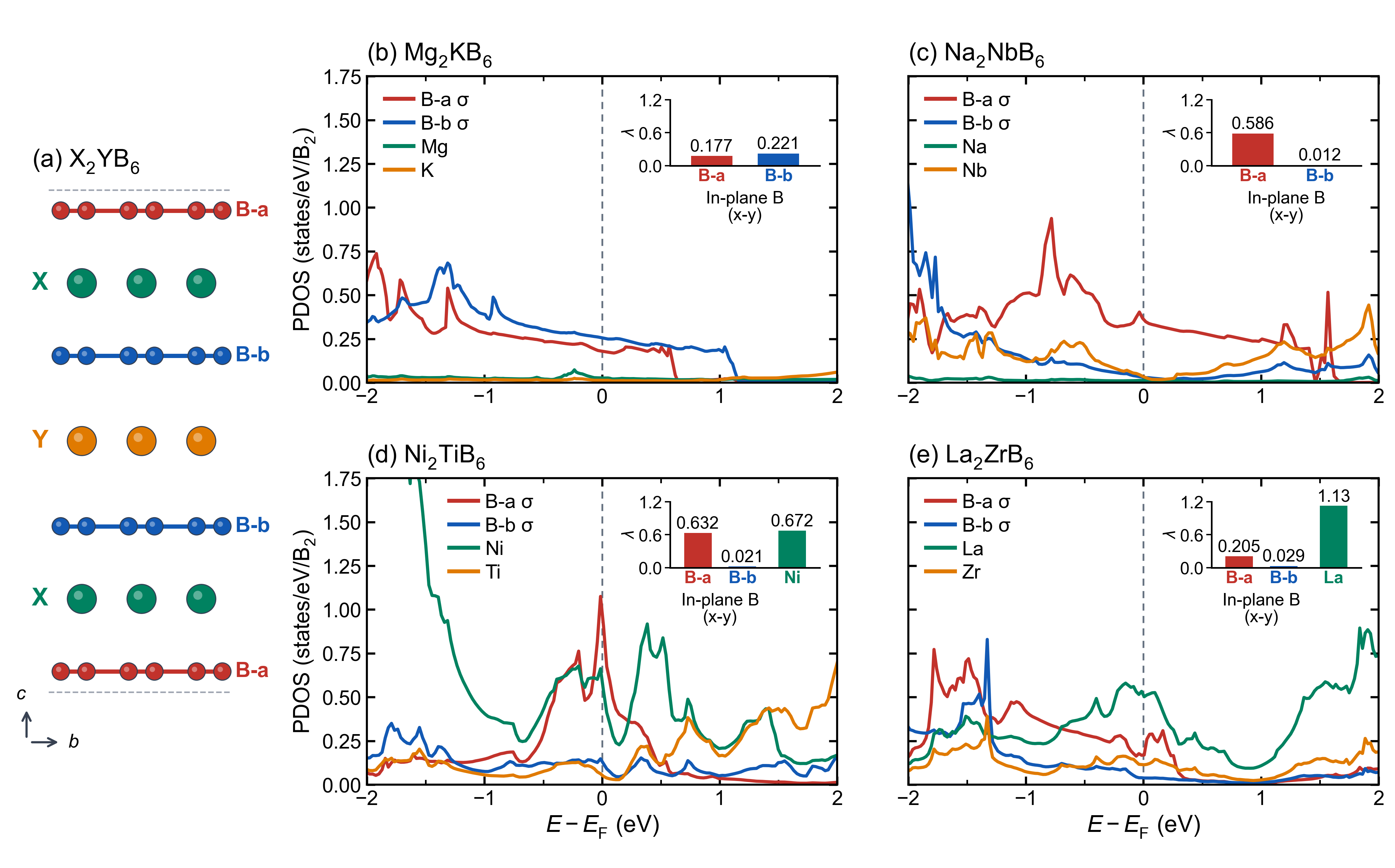}
  \caption{%
    (a) Stacking sequence of X$_{2}$YB$_{6}$. Electronic densities of states projected onto
    B-a and B-b $\sigma$ orbitals and onto X and Y atoms in (b) Mg$_{2}$KB$_{6}$, (c)
    Na$_{2}$NbB$_{6}$, (d) Ni$_{2}$TiB$_{6}$, and (e) La$_{2}$ZrB$_{6}$. The dashed lines
    mark $E_{\mathrm{F}}$. The insets show the contributions to $\lambda$ from in-plane
    vibrations of a single B-a layer and a single B-b layer. The Ni and La contributions
    include all three displacement directions. The total in-plane B contribution includes
    one B-a layer and both equivalent B-b layers.}
  \label{fig:dos}
\end{figure*}

We use MgB$_{2}$ as the reference for comparing the ten compounds with higher
$T_{\mathrm{c}}$. For MgB$_{2}$, we calculate $\lambda = 0.66$, $\omega_{\log} = 713$~K, and
$T_{\mathrm{c}} = 22.3$~K. The strongest coupling occurs along $\Gamma$--A on the B--B
bond-stretching branch derived from the $E_{2g}$ mode at $\Gamma$ [Fig.~\ref{fig:mgb2}(a)].
In-plane B vibrations account for 0.427, or 65\% of $\lambda$ [Fig.~\ref{fig:mgb2}(b)].
These vibrations couple strongly to holes in the B $\sigma$ bands formed by the in-plane
$p_x$ and $p_y$ orbitals [Fig.~\ref{fig:doping}(a)].

Since replacing Mg with different elements in X$_{2}$YB$_{6}$ can introduce electron or hole
doping, we first examine the effect of band filling by varying the electron count in
MgB$_{2}$ while keeping the atomic species unchanged. Removing 0.33 electrons per B$_{2}$
unit raises the $\sigma$ band edges relative to $E_{\mathrm{F}}$ and enlarges the
$\sigma$-hole pockets [Fig.~\ref{fig:doping}(b)], increasing the B $\sigma$ density of
states at the Fermi level, $N_{\sigma}(E_{\mathrm{F}})$, from 0.198 to
0.225~states/eV/B$_{2}$. Conversely, adding 0.33 electrons per B$_{2}$ unit lowers the
$\sigma$ band edges and reduces $N_{\sigma}(E_{\mathrm{F}})$ to 0.128~states/eV/B$_{2}$. The
$\sigma$ band maximum then lies just below $E_{\mathrm{F}}$ at $\Gamma$ but remains above it
at A [Fig.~\ref{fig:doping}(c)].

Metal substitution also changes the local environment of each B layer. In X$_{2}$YB$_{6}$,
the B-a layer lies between two X layers, whereas each of the two equivalent B-b layers lies
between an X and a Y layer [Fig.~\ref{fig:dos}(a)]. Differences in charge transfer and
orbital hybridization between the two environments modify the B $\sigma$ states near
$E_{\mathrm{F}}$. We therefore compare $N_{\sigma}(E_{\mathrm{F}})$ and the contributions of
in-plane B vibrations to $\lambda$ separately for the two types of B layers.

\begin{figure*}[!tp]
  \centering
  \includegraphics[width=0.97\textwidth]{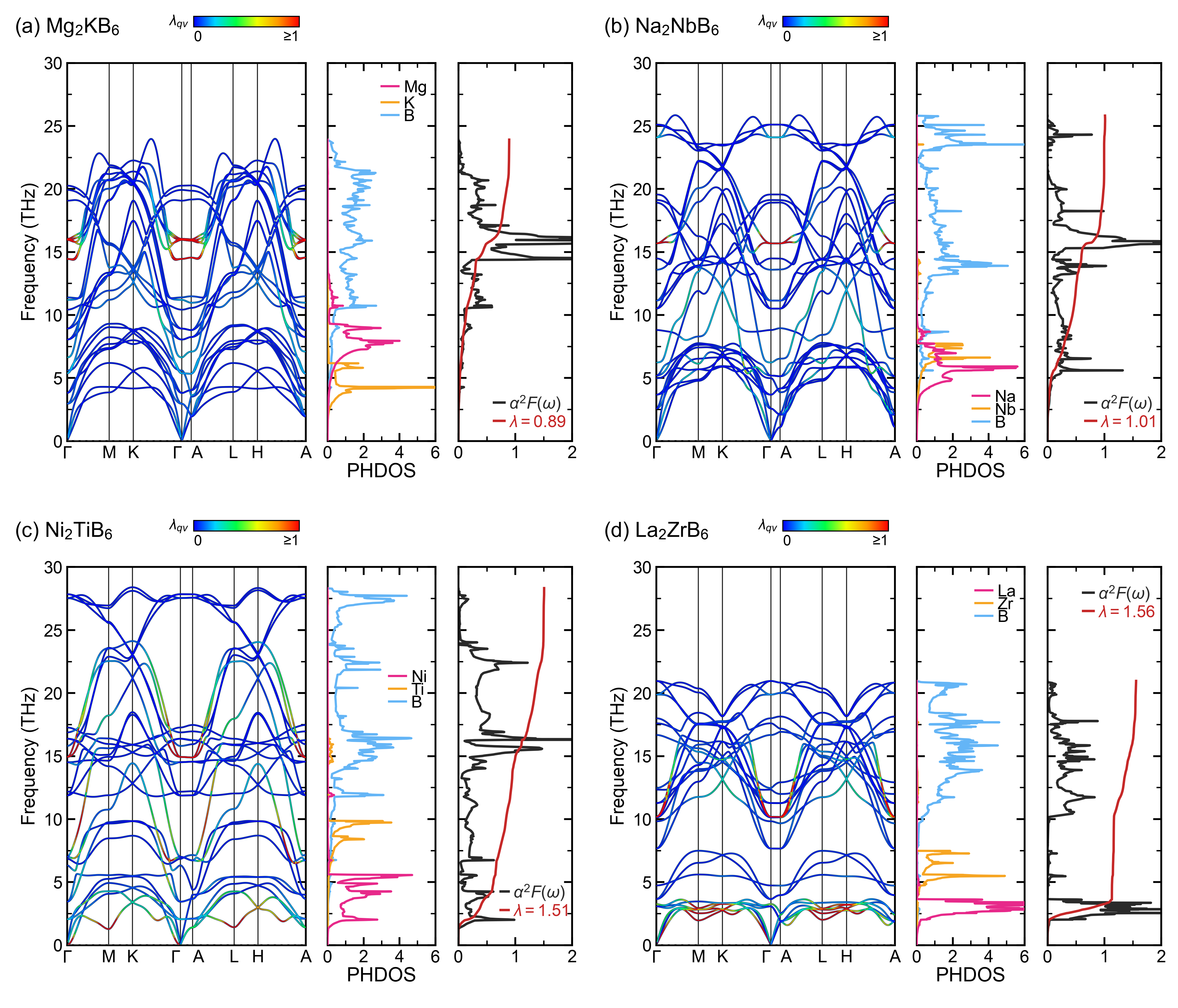}
  \caption{%
    Phonon dispersions colored by $\lambda_{q\nu}$, atom-projected phonon densities of
    states (PHDOS), Eliashberg spectral functions $\alpha^2 F(\omega)$ (black), and
    cumulative $\lambda$ (red) for (a) Mg$_{2}$KB$_{6}$, (b) Na$_{2}$NbB$_{6}$, (c)
    Ni$_{2}$TiB$_{6}$, and (d) La$_{2}$ZrB$_{6}$. The color scale saturates at
    $\lambda_{q\nu} = 1$.}
  \label{fig:phonons}
\end{figure*}

In Mg$_{2}$KB$_{6}$, the B-a layer is sandwiched between two Mg layers, whereas each B-b
layer lies between an Mg layer and a K layer [Fig.~\ref{fig:dos}(a)]. Bader
analysis~\cite{ref55,ref56} shows that each B atom gains 0.769~$e$ on B-a, close to the
value of 0.798~$e$ in MgB$_{2}$, but only 0.586~$e$ on B-b owing to the weaker electron
donation from K. The smaller charge transfer to B-b is consistent with the upward shift of
its $\sigma$ bands and the increased $\sigma$-hole concentration. Consequently, the upper
$\sigma$ bands along $\Gamma$--A are predominantly derived from the B-b layers
[Fig.~\ref{fig:bands}(a)]. Compared with 0.198~states/eV/B$_{2}$ in MgB$_{2}$,
$N_{\sigma}(E_{\mathrm{F}})$ increases to 0.256~states/eV/B$_{2}$ on B-b but decreases
slightly to 0.180~states/eV/B$_{2}$ on B-a [Fig.~\ref{fig:dos}(b)]. The layer average of
0.230~states/eV/B$_{2}$ is close to the value of 0.225~states/eV/B$_{2}$ for MgB$_{2}$ with
the same nominal hole concentration of 0.33 holes per B$_{2}$ [Fig.~\ref{fig:doping}(b)].
Consistent with its higher $N_{\sigma}(E_{\mathrm{F}})$, each B-b layer contributes 0.221 to
$\lambda$ through in-plane vibrations, compared with 0.177 for the B-a layer
[Fig.~\ref{fig:dos}(b)]. The total contribution from in-plane B vibrations increases from
0.427 in MgB$_{2}$ to 0.618 in Mg$_{2}$KB$_{6}$, accounting for most of the increase in
$\lambda$ from 0.66 to 0.89. High-frequency B modes remain strongly coupled to electrons
along $\Gamma$--A [Fig.~\ref{fig:phonons}(a)]. Accordingly, $\omega_{\log}$ remains
relatively high at 640~K, and $T_{\mathrm{c}}$ increases from 22.3~K in MgB$_{2}$ to 39.0~K
in Mg$_{2}$KB$_{6}$.

In Na$_{2}$NbB$_{6}$, the B-a layer lies between two Na layers, whereas each B-b layer lies
between a Na layer and an Nb layer [Fig.~\ref{fig:dos}(a)]. Bader analysis shows that each B
atom gains 0.372~$e$ on B-a and 0.548~$e$ on B-b, both below the 0.798~$e$ in MgB$_{2}$. The
$\sigma$ bands respond differently on the two layers. The B-a $\sigma$ bands retain the
characteristic dispersion of MgB$_{2}$ but shift upward relative to $E_{\mathrm{F}}$,
extending well above $E_{\mathrm{F}}$ along $\Gamma$--A [Fig.~\ref{fig:bands}(b)].
Accordingly, $N_{\sigma}(E_{\mathrm{F}})$ on B-a increases from 0.198~states/eV/B$_{2}$ in
MgB$_{2}$ to 0.362~states/eV/B$_{2}$ [Fig.~\ref{fig:dos}(c)]. Several bands, however, have
both Nb $d$ and B-b $\sigma$ character, indicating hybridization between Nb $d$ and B-b $p$
states [Fig.~\ref{fig:bands}(b)]. This hybridization shifts B-b $\sigma$ spectral weight to
lower energies, leaving little B-b $\sigma$ character at $E_{\mathrm{F}}$ and reducing
$N_{\sigma}(E_{\mathrm{F}})$ to 0.030~states/eV/B$_{2}$. The layer dependence of
$N_{\sigma}(E_{\mathrm{F}})$ is also apparent in the in-plane EPC contributions. In-plane
B-a vibrations contribute 0.586 to $\lambda$, compared with only 0.012 per B-b layer
[Fig.~\ref{fig:dos}(c)]. The B-a layer alone accounts for 96\% of the total in-plane B
contribution, which increases from 0.427 in MgB$_{2}$ to 0.610 in Na$_{2}$NbB$_{6}$.
Low-frequency metal vibrations also contribute more to $\lambda$ in Na$_{2}$NbB$_{6}$ than
in MgB$_{2}$ [Fig.~\ref{fig:phonons}(b)]. Together, these changes account for much of the
increase in $\lambda$ from 0.66 in MgB$_{2}$ to 1.01 in Na$_{2}$NbB$_{6}$. The shift in EPC
spectral weight toward lower frequencies reduces $\omega_{\log}$ from 713 to 500~K. The
increase in $\lambda$ outweighs this reduction and raises $T_{\mathrm{c}}$ from 22.3 to
37.8~K.

Ni$_{2}$TiB$_{6}$ exhibits the highest calculated $T_{\mathrm{c}}$ among the ten compounds.
All magnetic configurations we tested converged to a nonmagnetic state. In
Ni$_{2}$TiB$_{6}$, the B-a layer lies between two Ni layers, whereas each B-b layer lies
between Ni and Ti layers. Strong hybridization between Ni $d$ and B-a $p$ states
reconstructs the B-a $\sigma$ bands [Fig.~\ref{fig:bands}(c)]. The B-a $\sigma$ states lose
much of the characteristic dispersion seen in MgB$_{2}$ [Fig.~\ref{fig:doping}(a)] and
spread across several hybridized bands near $E_{\mathrm{F}}$. The B-a $\sigma$ density of
states peaks sharply near $E_{\mathrm{F}}$, and $N_{\sigma}(E_{\mathrm{F}})$ reaches
0.987~states/eV/B$_{2}$, nearly five times that in MgB$_{2}$ [Fig.~\ref{fig:dos}(d)]. By
comparison, $N_{\sigma}(E_{\mathrm{F}})$ on B-b is only 0.133~states/eV/B$_{2}$. The Ni
contribution to the density of states at $E_{\mathrm{F}}$ is 0.595~states/eV/B$_{2}$. The
large B-a $\sigma$ and Ni densities of states at $E_{\mathrm{F}}$ coincide with strong
coupling to both in-plane B-a vibrations and Ni vibrations. In-plane B-a vibrations
contribute 0.632 to $\lambda$, compared with only 0.021 from each B-b layer
[Fig.~\ref{fig:dos}(d)]. Ni vibrations contribute 0.672 to $\lambda$, nearly equal to the
total contribution from in-plane B vibrations (0.675). Together, Ni and in-plane B-a
vibrations account for approximately 86\% of the total $\lambda$. Coupling to low-frequency
Ni modes and high-frequency B modes raises $\lambda$ from 0.66 in MgB$_{2}$ to 1.51 in
Ni$_{2}$TiB$_{6}$. Both sets of modes couple strongly along several high-symmetry directions
[Fig.~\ref{fig:phonons}(c)]. Phonons below 10~THz contribute 0.84 to $\lambda$, of which
0.64 originates from Ni vibrations and 0.20 from B vibrations. These low-frequency modes
lower $\omega_{\log}$ to 331~K, compared with 713~K in MgB$_{2}$, yet the gain in $\lambda$
raises the Allen--Dynes $T_{\mathrm{c}}$ to 43.8~K.

La$_{2}$ZrB$_{6}$ has a lower $T_{\mathrm{c}}$ than Ni$_{2}$TiB$_{6}$ (27.0 versus 43.8~K),
although its $\lambda$ slightly exceeds that of Ni$_{2}$TiB$_{6}$ (1.56 versus 1.51). La
states dominate at $E_{\mathrm{F}}$, and $N_{\sigma}(E_{\mathrm{F}})$ on both B-a and B-b
(0.169 and 0.038~states/eV/B$_{2}$, respectively) falls below the MgB$_{2}$ value
[Figs.~\ref{fig:dos}(e) and \ref{fig:bands}(d)]. In-plane B vibrations contribute only 0.263
to $\lambda$. La vibrations contribute 1.13, or about 72\% of $\lambda$. The concentration
of coupling in low-frequency La modes [Fig.~\ref{fig:phonons}(d)] lowers $\omega_{\log}$ to
197~K, the lowest value among the ten compounds.

The other five X$_{2}$YB$_{6}$ compounds follow the same pattern [Figs.~\ref{fig:other-dos}
and \ref{fig:other-phonons}(a)--\ref{fig:other-phonons}(e)]. In Mg$_{2}$NaB$_{6}$, both
$N_{\sigma}(E_{\mathrm{F}})$ and the in-plane contribution to $\lambda$ per layer are larger
on B-b, as in Mg$_{2}$KB$_{6}$. In Na$_{2}$YB$_{6}$ (Y = Al, Ti, Zr, or Ta), both quantities
are larger on B-a, as in Na$_{2}$NbB$_{6}$. KAlB$_{4}$ is isoelectronic with MgB$_{2}$ but
has a higher calculated $T_{\mathrm{c}}$. Qiao \emph{et~al.}~\cite{ref57} attributed this
enhancement to Stark-induced splitting and flattening of the B $\sigma$ bands and softening
of the in-plane $E_{2g}$ modes. Our calculated $\lambda$ of 0.78
[Fig.~\ref{fig:other-phonons}(f)] is close to their value of 0.75. Our isotropic
Allen--Dynes estimate of $T_{\mathrm{c}}$ is 32.3~K, compared with 67--73~K from their
anisotropic Migdal--Eliashberg calculations. Neglecting gap anisotropy may account for part
of this difference.

\section{Discussion}
\label{sec:discussion}

The nine X$_{2}$YB$_{6}$ compounds reveal a common feature of superconductivity in
MgB$_{2}$-type layered borides. Metal substitution changes both the filling and dispersion
of the B $\sigma$ bands through charge transfer and orbital hybridization. Because the two
inequivalent B layers have different neighboring metal atoms, these changes redistribute the
B $\sigma$ states between the layers. In Mg$_{2}$KB$_{6}$, the B-b layers adjacent to K have
a higher $N_{\sigma}(E_{\mathrm{F}})$ and contribute more to $\lambda$ through in-plane
vibrations per layer. The opposite trend occurs in Na$_{2}$NbB$_{6}$ and Ni$_{2}$TiB$_{6}$,
where the in-plane B contribution is dominated by the B-a layer. This correlation holds
across all nine compounds and suggests that the local chemical environment of individual B
layers can be used to tune EPC. Metal vibrations provide a further contribution to
$\lambda$, particularly in Ni$_{2}$TiB$_{6}$ and La$_{2}$ZrB$_{6}$. In La$_{2}$ZrB$_{6}$,
strong coupling to low-frequency La vibrations leads to a large $\lambda$ but a low
$\omega_{\log}$. Ni$_{2}$TiB$_{6}$ retains substantial coupling to higher-frequency B
vibrations, yielding a higher $\omega_{\log}$ (331 versus 197~K) and a higher
$T_{\mathrm{c}}$ (43.8 versus 27.0~K) at comparable $\lambda$. These results suggest that
higher $T_{\mathrm{c}}$ can be achieved by selecting metal combinations that enhance EPC
while preserving strong coupling to high-frequency B vibrations.

Exploring a wide range of metal combinations requires efficient screening of both structural
stability and superconducting properties. While the zone-center EPC descriptor
$\lambda_{\Gamma}$ reduces the cost of evaluating EPC~\cite{ref7,ref29}, structural
relaxation and convex-hull construction remain computationally demanding. Combining
MatterSim with $\lambda_{\Gamma}$ screening addresses both computational bottlenecks. In the
present study, MatterSim relaxation and convex-hull prescreening reduce the number of
structures requiring DFT optimization from 5,928 to 741, an eightfold reduction. Wang
\emph{et~al.}~\cite{ref7} investigated 66 ternary metal diboride systems involving 12
metallic elements at substitution ratios of 1/4, 1/2, and 3/4. Chen
\emph{et~al.}~\cite{ref29} subsequently extended the search to binary and ternary borides
available in the Materials Project database. Here, systematic substitution across 39
metallic elements allows us to explore hypothetical structures at additional substitution
ratios of 1/3 and 2/3. These ratios generate the X$_{2}$YB$_{6}$ structures that account for
nine compounds with calculated $T_{\mathrm{c}}$ values above that of MgB$_{2}$. The
prevalence of this structural family highlights the importance of including substitution
ratios and atomic arrangements that are underrepresented in existing databases.

\section{Conclusions}
\label{sec:conclusions}

We developed a hierarchical screening workflow combining MatterSim-based convex-hull
prescreening with the zone-center EPC descriptor $\lambda_{\Gamma}$ to identify potential
superconductors among MgB$_{2}$-type layered ternary borides. Starting from 5,928
substitutional structures, we identified 25 dynamically stable candidates with favorable
formation energetics and enhanced $\lambda_{\Gamma}$. MatterSim reproduces the overall
stability trends obtained from DFT, supporting its use for large-scale prescreening. Full
Brillouin-zone DFPT calculations predict that ten compounds, comprising nine X$_{2}$YB$_{6}$
borides and KAlB$_{4}$, have Allen--Dynes $T_{\mathrm{c}}$ values exceeding that of
MgB$_{2}$ (22.3~K) calculated under the same conditions. Combining MatterSim-based stability
prescreening with zone-center EPC calculations improves the efficiency of high-throughput
searches for superconducting materials.

Metal substitution redistributes the B $\sigma$ states between inequivalent layers through
charge transfer and orbital hybridization. In all nine X$_{2}$YB$_{6}$ compounds, the B
layer with the higher $N_{\sigma}(E_{\mathrm{F}})$ contributes more to $\lambda$ through
in-plane vibrations. Metal vibrations provide an additional contribution to EPC but can
substantially lower $\omega_{\log}$. In La$_{2}$ZrB$_{6}$, low-frequency La vibrations
dominate the coupling, resulting in an $\omega_{\log}$ of 197~K. In Ni$_{2}$TiB$_{6}$, both
low-frequency Ni and higher-frequency B vibrations contribute strongly to EPC. Despite
comparable $\lambda$ values, Ni$_{2}$TiB$_{6}$ retains a considerably higher $\omega_{\log}$
of 331~K and achieves the highest calculated $T_{\mathrm{c}}$ of 43.8~K among the screened
compounds. These results suggest that tuning the layer-resolved B $\sigma$ states and
enhancing the coupling to metal vibrations offer a promising route to higher
$T_{\mathrm{c}}$ in MgB$_{2}$-type borides.

\begin{acknowledgments}
The work at Jimei University was supported by the National Natural Science Foundation of
China (Grant No.~12404077) and the Natural Science Foundation of Fujian Province (Grant
No.~2024J01726). The work at Xiamen University was supported by the National Natural Science
Foundation of China (Grant No.~T2422016). V.A. was supported by the U.S.~Department of
Energy, Office of Basic Energy Sciences, Division of Materials Science and Engineering. Ames
National Laboratory is operated for the U.S.~Department of Energy by Iowa State University
under Contract No.~DE-AC02-07CH11358.
\end{acknowledgments}

\onecolumngrid
\clearpage
\section*{References}
\twocolumngrid
\renewcommand{\bibsection}{}
\renewcommand{\bibfont}{\small\setlength{\baselineskip}{10.15pt}}
\makeatletter
\let\auto@bib@innerbib\@empty
\makeatother

\clearpage
\onecolumngrid
\setcounter{figure}{0}
\renewcommand{\thefigure}{S\arabic{figure}}
\renewcommand{\theHfigure}{S\arabic{figure}}
\pdfbookmark[0]{Supplemental Material}{supplement}

\begin{figure}[!htbp]
  \centering
  \includegraphics[width=\textwidth]{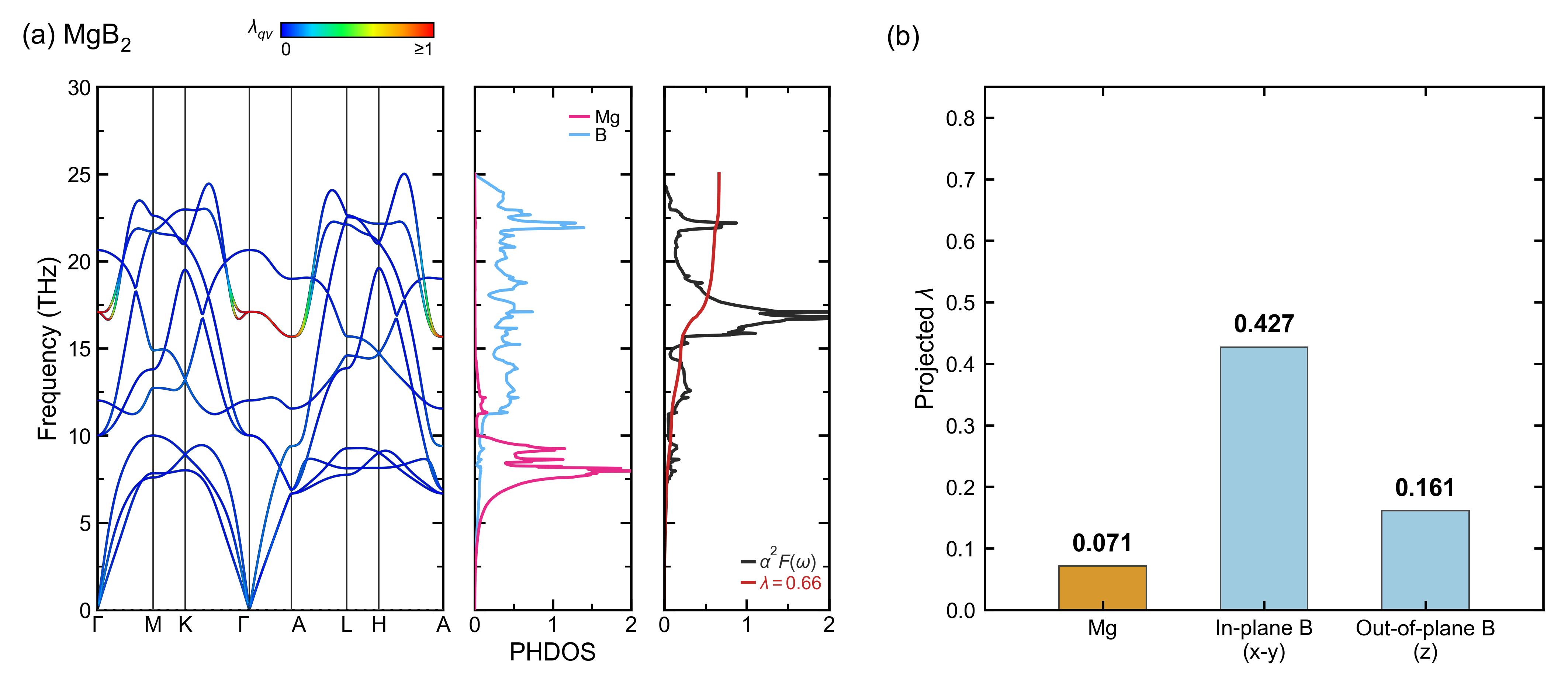}
  \caption{%
    (a) Phonon dispersion colored by the mode-resolved electron--phonon coupling
    $\lambda_{q\nu}$, atom-projected phonon density of states, Eliashberg spectral function
    $\alpha^2 F(\omega)$, and cumulative $\lambda$ of MgB$_{2}$. (b) Contributions to
    $\lambda$ from Mg vibrations and from in-plane and out-of-plane B vibrations, obtained
    by projecting the phonon eigenvectors onto the corresponding atomic displacements.}
  \label{fig:mgb2}
\end{figure}

\begin{figure}[!htbp]
  \centering
  \includegraphics[width=\textwidth]{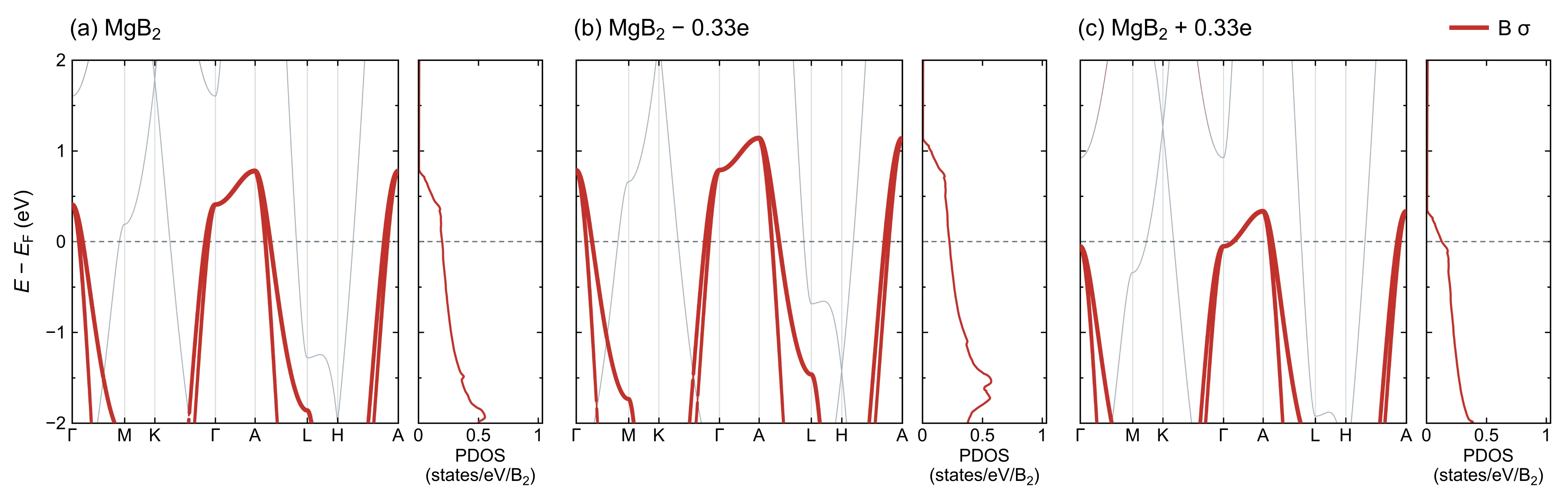}
  \caption{%
    B $\sigma$-projected electronic bands and densities of states of (a) undoped MgB$_{2}$,
    (b) MgB$_{2}$ with 0.33 electrons removed per formula unit, and (c) MgB$_{2}$ with 0.33
    electrons added per formula unit. The width of the red bands indicates the B $p_x$ and
    $p_y$ weight. The dashed line marks the Fermi level of each calculation.}
  \label{fig:doping}
\end{figure}

\begin{figure}[p]
  \centering
  \includegraphics[width=\textwidth]{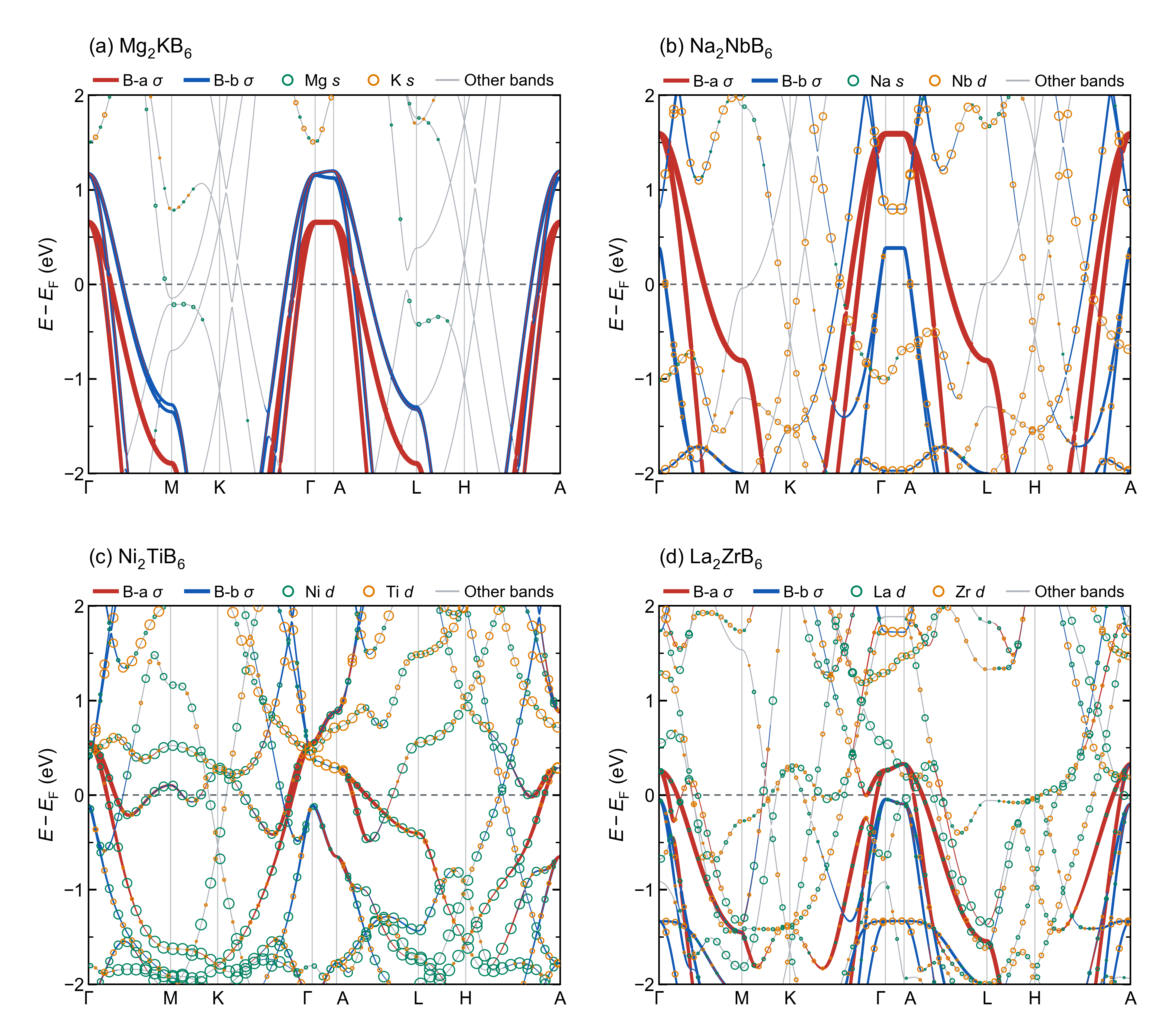}
  \caption{%
    Orbital-projected electronic band structures of (a) Mg$_{2}$KB$_{6}$, (b)
    Na$_{2}$NbB$_{6}$, (c) Ni$_{2}$TiB$_{6}$, and (d) La$_{2}$ZrB$_{6}$. Red and blue lines
    show the $\sigma$ character of the B-a and B-b layers, respectively. Green and orange
    open circles denote the orbital projections of X and Y, respectively, with their sizes
    indicating the corresponding orbital weights. The $s$ orbitals are shown for Mg, Na, and
    K, and the $d$ orbitals for Nb, Ni, Ti, La, and Zr. The dashed horizontal line marks
    $E_{\mathrm{F}}$. The layer labels follow Fig.~\ref{fig:dos}(a).}
  \label{fig:bands}
\end{figure}

\begin{figure}[p]
  \centering
  \includegraphics[width=\textwidth]{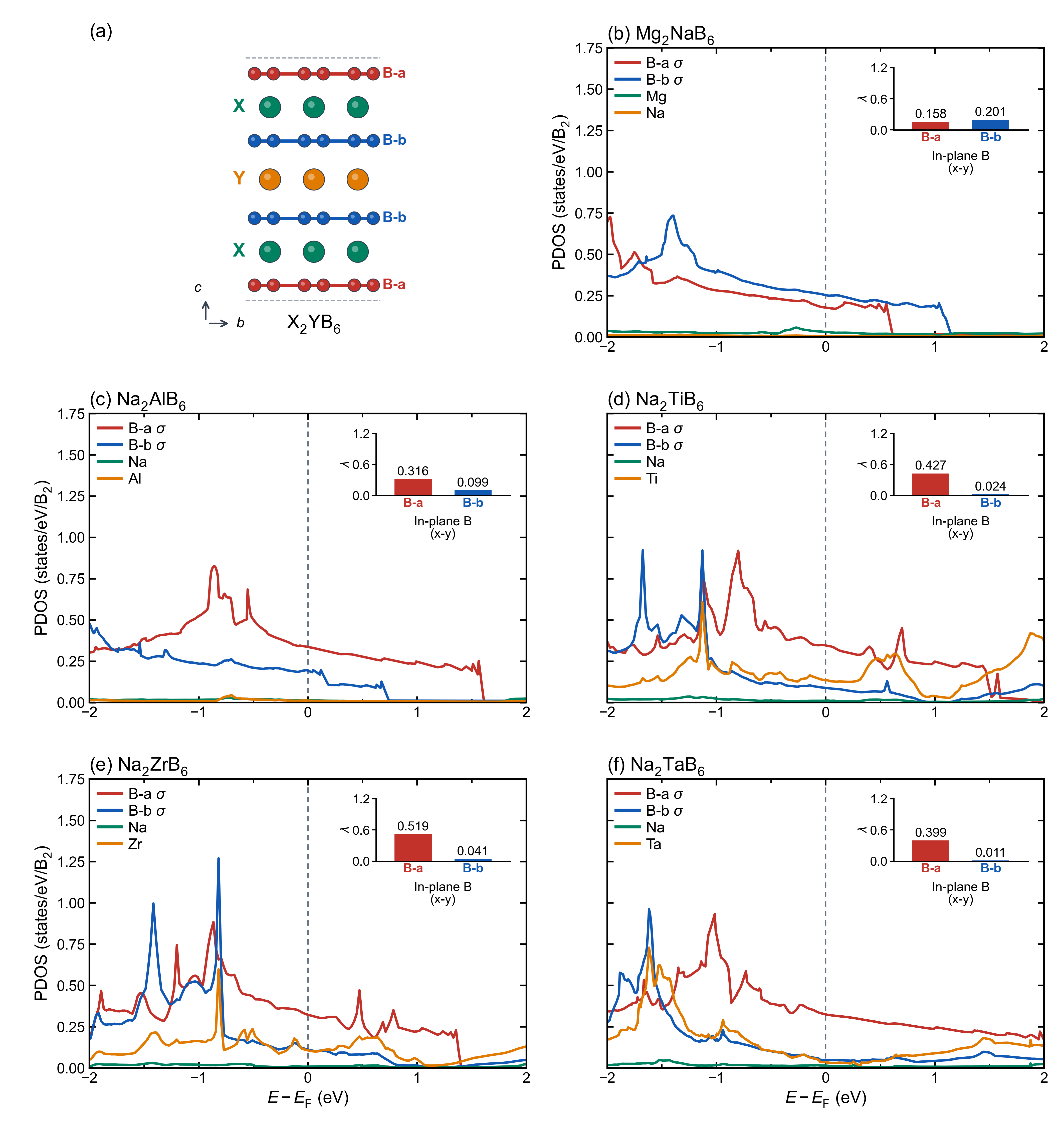}
  \caption{%
    (a) Layer stacking in X$_{2}$YB$_{6}$. (b)--(f) Layer-resolved B $\sigma$ and metal
    densities of states for Mg$_{2}$NaB$_{6}$, Na$_{2}$AlB$_{6}$, Na$_{2}$TiB$_{6}$,
    Na$_{2}$ZrB$_{6}$, and Na$_{2}$TaB$_{6}$, respectively. Insets give the contributions to
    $\lambda$ from in-plane vibrations of one B-a layer (red) and one B-b layer (blue). The
    two equivalent B-b layers contribute equally to $\lambda$. The total in-plane B
    contribution includes one B-a layer and both B-b layers. The vertical dashed line marks
    $E_{\mathrm{F}}$.}
  \label{fig:other-dos}
\end{figure}

\begin{figure}[p]
  \centering
  \includegraphics[width=\textwidth,height=0.90\textheight,keepaspectratio]{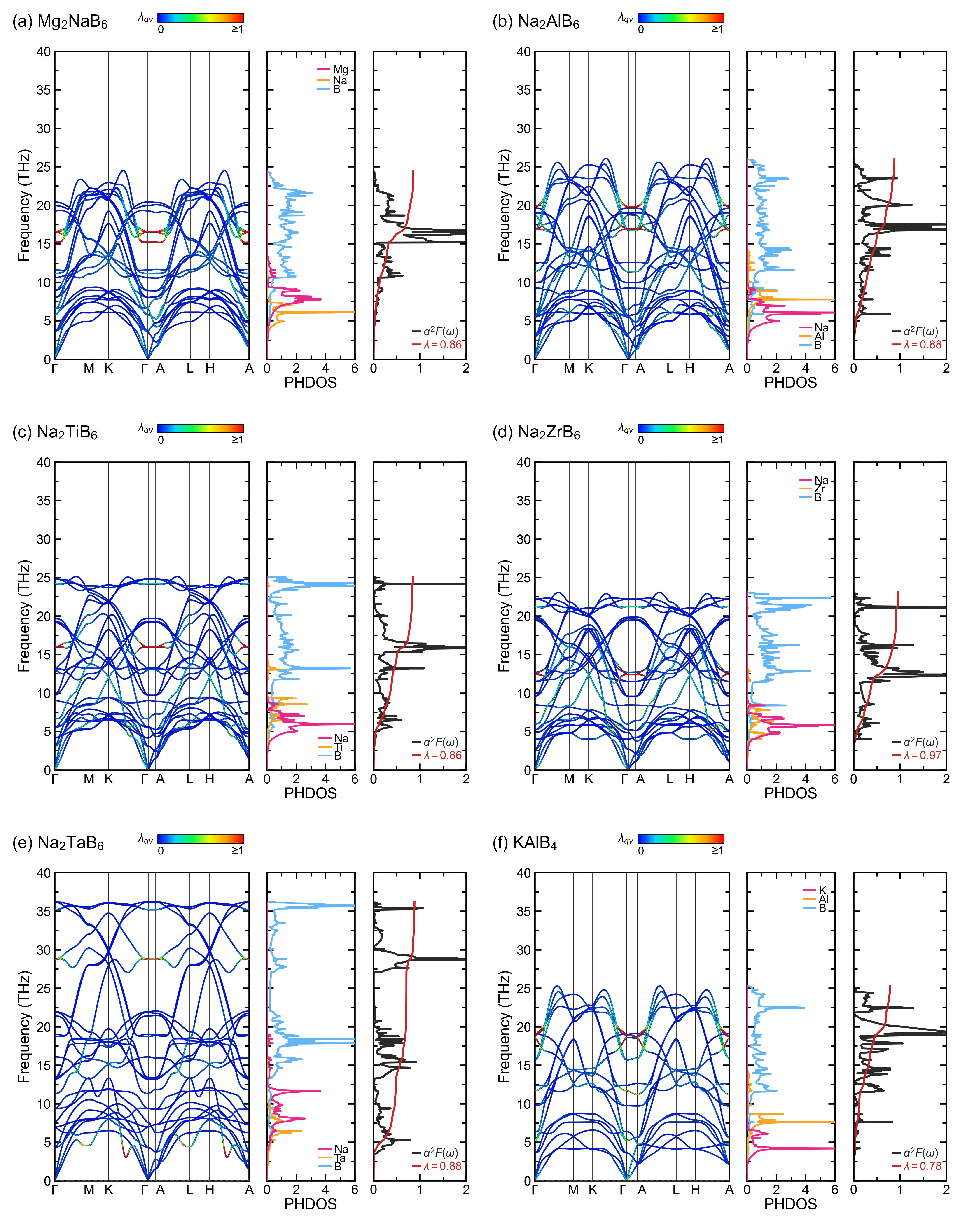}
  \caption{%
    Phonon dispersions, atom-projected phonon densities of states, Eliashberg spectral
    functions, and cumulative $\lambda$ for (a) Mg$_{2}$NaB$_{6}$, (b) Na$_{2}$AlB$_{6}$,
    (c) Na$_{2}$TiB$_{6}$, (d) Na$_{2}$ZrB$_{6}$, (e) Na$_{2}$TaB$_{6}$, and (f) KAlB$_{4}$.
    The color and line conventions follow Fig.~\ref{fig:phonons}.}
  \label{fig:other-phonons}
\end{figure}

\begin{center}
  {\large\bfseries Supplemental Material\par}
  \vspace{0.55em}
  {\large\bfseries \PaperTitle\par}
  \vspace{0.75em}
  Feng Zheng \emph{et al.}\par
  \vspace{0.65em}
  This PDF contains Supplementary Figures~\ref{fig:mgb2}--\ref{fig:other-phonons}.
\end{center}

\clearpage

\clearpage

\clearpage

\end{document}